\documentclass[aps,prc,twocolumn,superscriptaddress,floatfix,amsmath,amssymb,nofootinbib,longbibliography]{revtex4-2}

\usepackage{bbm}
\usepackage{dcolumn}
\usepackage{amsfonts}
\usepackage{amsthm}
\usepackage{bm}
\usepackage{bbold}
\usepackage{color}
\usepackage{braket}
\usepackage{graphicx}
\usepackage[caption=false]{subfig}
\usepackage{orcidlink}
\usepackage{tabularx}

\usepackage{xcolor}

\usepackage{hyperref}
\hypersetup{
    colorlinks = true,
    citecolor  = blue,
    linkcolor  = blue,
    urlcolor  = blue
}

\newcommand{\magicint}{1.8/2.0 (EM)}

\newcommand{\ai}{\textit{ab initio}}
\newcommand{\eg}{\textit{e.g.}}
\newcommand{\ie}{\textit{i.e.}}

\newcommand{\MeV}{\ensuremath{\text{MeV}}}
\newcommand{\keV}{\ensuremath{\text{keV}}}

\newcommand{\elem}[2]{\ensuremath{^{#2}\text{#1}}}

\newcommand{\Nho}{\ensuremath{N\hbar \omega}}

\newcommand{\Xmax}[1]{\ensuremath{{#1}_\text{max}}}

\newcommand{\Nmax}{\Xmax{N}}
\newcommand{\epshbci}{\epsilon_\text{HBCI}}

\newcommand{\la}{\langle}
\newcommand{\ra}{\rangle}

\newcommand{\ph}[1]{\ensuremath{#1\text{p}#1\text{h}}}

\newcommand{\basis}[1]{\mathcal{B}^{[#1]}}
\newcommand{\dimension}{\mathcal{D}}

\begin{document}

\title{Large-scale configuration interaction for nuclear structure: \\
A heat-bath selection algorithm}

\allowdisplaybreaks

\author{A.~Tichai \orcidlink{0000-0002-0618-0685}}
\email{alexander.tichai@tu-darmstadt.de}
\affiliation{Technische Universit\"at Darmstadt, Department of Physics, 64289 Darmstadt, Germany}
\affiliation{ExtreMe Matter Institute EMMI, GSI Helmholtzzentrum f\"ur Schwerionenforschung GmbH, 64291 Darmstadt, Germany}
\affiliation{Max-Planck-Institut f\"ur Kernphysik, Saupfercheckweg 1, 69117 Heidelberg, Germany}

\begin{abstract}
Configuration interaction (CI) is a well-established many-body approach for exploring the rich phenomenology of atomic nuclei. However, its applicability is severely constrained by the exponential growth of the underlying configuration space. In this work, we introduce a novel iterative heat-bath selection algorithm to identify the most relevant many-body configurations. By selectively retaining the dominant determinants, our approach substantially reduces the dimensionality of the many-body Hilbert space while maintaining high accuracy and providing systematic control over the resulting uncertainties in nuclear observables. We benchmark the method in small spaces for which exact solutions are computationally feasible and apply it to large-scale calculations of ground and excited states in $^{16}\mathrm{O}$, employing chiral two- and three-nucleon interactions. Our results establish an efficient and systematically improvable framework for extending no-core CI calculations to heavier nuclei.
\end{abstract}

\maketitle

\section{Introduction}
Large-scale configuration-interaction (CI) frameworks have been successfully employed across a broad range of quantum many-body problems, spanning condensed-matter theory~\cite{Herzog2025andersonmodel}, electronic-structure theory~\cite{David1999review}, and nuclear physics~\cite{Navr09NCSMdev,Barr13PPNP}. Its conceptual simplicity makes the CI approach particularly appealing for nuclear-structure calculations, as ground and excited states are treated on an equal footing, while spectroscopic observables, such as electroweak moments and transition strengths, can be computed naturally for both closed- and open-shell nuclei based on nuclear two- and three-body interactions.

The core idea of the CI approach is expanding the stationary Schr\"odinger equation
\begin{align}
    H |\Psi_k \ra = E_k |\Psi_k \ra    
    \label{eq:seq}
\end{align}
in a finite configuration basis leading to an eigenvalue problem that is numerically treated using large-scale diagonalization techniques~\cite{Caur05RMP}.
Over the years, the nuclear community has developed a large variety of configuration mixing frameworks, that taylor the configuration basis to the key correlations of the target nucleus, \eg{}, using the generator coordinate method~\cite{Bender2008gcm,Bally2024taurusII}, the Monte-Carlo shell model~\cite{Otsuka2001mcsm,Shimizu2025mcsm}, or symmetry-adapted formulations of the (no-core) shell model~\cite{Dytrych2018emergentsymmetry,Launey:2021sua,Launey2026review}.
This in particular allows for an efficient microscopic description of nuclear collectivity~\cite{RingSchuck}.
Still, in the simplest case, the configuration basis is built from a set of simple Slater determinants that are easy to process numerically.
However, the simplicity of the basis states eventually requires the use of large basis sets to capture complex many-body correlations in the nuclear wave function.
As one is commonly interested in extremal eigenvalues, \eg{}, the energetically lowest bound states, very large dimensions can be treated in a numerical diagonalization using Lanczos techniques~\cite{Caur05RMP}. While nuclear physicists routinely target matrices of linear dimension up to $\dimension \approx 10^{11}$, quantum chemists have recently broken the one-trillion configuration limit~\cite{Gao2025ci}.

While the configuration basis rapidly grows with mass number and the size of the single-particle basis, it turns out that the wave function of the target low-lying eigenstates is often strongly concentrated in a relatively small subset of configurations, whereas the vast majority have only negligible impact on the structure of the many-body state. The central idea of selected configuration interaction (SCI) is therefore to identify such configurations \emph{a priori} and exclude them from the computationally expensive diagonalization~\cite{Bender1969ci,Huron1973cipsi,Buenker1974}. Similar approaches have been migrated to the realm of nuclear structure in the context of importance-truncation (IT) techniques that allowed extending the reach of no-core diagonalizations towards heavier isotopes~\cite{Roth:2007sv,Roth09ImTr,Krus13ext,Tich19NatNCSM}, larger active spaces in shell model calculations~\cite{Stumpf:2015lma}, and were later extended to systems with strangeness~\cite{Wirth2017hyperitncsm}. Using configuration bases of the order of $\dimension \sim 10^{7-8}$ has been demonstrated to accurately capture bulk properties at little loss in accuracy.
In parallel, stochastically driven CI approaches are witnessing growing interest in the nuclear community, advancing precision calculations of infinite nuclear matter~\cite{Arthuis2022qmc,Hu:2025udi}, or binding energies of finite nuclei~\cite{Hu2026qmc,Hu2026qmclong}.

While the sampling of external determinants based on their perturbative impact has been shown to robustly identify important configurations, the sampling procedure itself is rather costly, as for each determinant the perturbative weight must be calculated. Therefore, simpler protocols have been developed; in this context, the \textit{heat-bath configuration interaction} (HBCI) framework emerged as a particularly simple alternative, as the selection is only based on the strength of the coupling to a single state~\cite{Holmes2016hbci,Sharma2017stohbci,Li2018semistohbci,Wang2026hbci}. This speeds up the selection process considerably, while at the same time allowing for accurate predictions, as large-scale calculations in electronic structure have demonstrated. This serves as strong motivation to transfer this approach to large-scale nuclear structure calculations. 

This work is structured as follows: In Sec.~\ref{sec:ci} we introduce the heat-bath configuration interaction framework and its implementation details. In Sec.~\ref{sec:benchmark} we benchmark the HBCI approach against the FCI solution and later extend it to large-scale numerical simulations for \elem{O}{16} in Sec.~\ref{sec:oxygen}. We continue with a wave function analysis in Sec.~\ref{sec:oxygen}. In Sec.~\ref{sec:comparison} we compare the HBCI framework against existing many-body frameworks, and finally conclude with a summary and future perspectives in Sec.~\ref{sec:summary}.

\section{Configuration interaction}
\label{sec:ci}
\subsection{Basic principles}
In the following, we aim to solve the stationary Schr\"odinger equation Eq.~\eqref{eq:seq} for a set of ground- and excited-state wave functions $| \Psi_k \ra$ and their respective eigenenergies $E_k$. Here $H$ denotes the nuclear Hamiltonian
\begin{align}
    H = T_\text{kin.} + V_\text{2N} + W_\text{3N} \, ,
\end{align}
consisting of the (intrinsic) kinetic energy $T_\text{kin} \equiv T - T_\text{c.o.m.}$, and the two- and three-nucleon interactions $V_\text{2N}$ and $W_\text{3N}$, respectively, written in
second-quantized form as 
\begin{subequations}
\begin{align}
    T_\text{kin.} &= \sum_{pq} t_{pq} \, c^\dagger_p c_q \, , \\
    V_\text{2N} &= \frac{1}{4}\sum_{pqrs} \bar v_{pqrs} \, c^\dagger_p c^\dagger_q c_s c_r \, , \\
    W_\text{3N} &= \frac{1}{36}\sum_{pqrstu} \bar w_{pqrstu} \, c^\dagger_p c^\dagger_q c^\dagger_r c_u c_t c_s \, , 
\end{align}
\end{subequations}
where the matrix elements $\bar v_{pqrs}$ and $\bar w_{pqrstu}$ are taken to be anti-symmetrized.
The single-particle basis is given by the eigenstates of the spherical Harmonic Oscillator (HO) Hamiltonian $c^\dagger_p | 0 \ra \equiv |p\ra = |n_p l_p j_p t_p m_p\ra$, where $n_p$ denotes the radial quantum number, $l_p$ the orbital angular momentum, $j_p$ the total angular momentum with projection $m_p$, and $t_p= \pm 1/2$ the isospin projections distinguishing protons and neutrons.

In the (nuclear) CI framework, we expand the eigenvalue problem Eq.~\eqref{eq:seq} in a basis of orthonormal Slater determinants $\mathcal{B} = \{ | \Phi_i \ra \}$ and solve the secular equation
\begin{align}
    H_{ij} \mathbf{C}_j = E \mathbf{C}_j \, ,
\end{align}
where the many-body matrix elements $H_{ij} = \la \Phi_i | H | \Phi_j \ra$ between Slater determinants are evaluated using Slater-Condon rules~\cite{Slater1929}. 
The vector $\mathbf{C}^{[k]}_j$ denotes the set of CI coefficients of the $k$-th eigenstate.
Numerically, the eigenstates and eigenenergies are obtained using Krylov subspace techniques such as the Lanczos algorithm~\cite{Lanczos:1950zz,Wu:2000} or the Davidson algorithm~\cite{Davidson1975}.

In the case of the so-called \emph{M-scheme}, the many-body basis is characterized by total angular-momentum projection $M$ and parity $\Pi$.
Traditionally, the configuration basis is truncated in terms of the number of relative HO excitation quanta $N_\text{max}$ as it allows for a rigorous center-of-mass factorization in the HO basis~\cite{Navr09NCSMdev}. This defines the well-established \emph{no-core shell model} (NCSM) that has been widely used in large-scale applications of light nuclei~\cite{Barr13PPNP}. 
However, even for low values of $\Nmax$, the dimension of the Hilbert space rapidly grows, making numerical calculations intractable. This calls for different truncation strategies to define the many-body basis.

\subsection{Heat-bath selection}
To cope with the extensive size of the Hilbert space in large-scale applications, the HBCI algorithm employs an adaptive construction of the many-body Hilbert space based on the estimated importance of individual configurations using a set of sequential update steps~\cite{Holmes2016hbci}. To this end, we denote with $\mathcal{B}^{[k]}$ the basis used in the $k$-th iteration and 
\begin{align}
    \mathcal{D}_k = \dim \basis{k}
\end{align}
its dimension. Typically, the initialization $\basis{0}$ is performed by filling the energetically lowest single-particle energies to obtain a (mean-field-like) base configuration consistent with the target symmetry sector $(M,\Pi)$. 
From there on, the enlargement procedure generates a sequence of bases 
\begin{align}
    \basis{0} \subset \basis{1} \subset ... \subset \basis{k} \subset \basis{k+1} \subset ... \, ,
\end{align} 
whose dimensions $\mathcal{D}_k$ grow monotonically.
Fixing a parent determinant $|\Phi_i\ra$, the HBCI selection criterion for the inclusion of a new determinant $|\Phi_j \ra$ is chosen as~\cite{Holmes2016hbci}
\begin{align}
    \max_k \, |c^{[k]}_{i}| \cdot | H_{ij} | > \epsilon_\text{HBCI} \, ,
    \label{eq:hbciselection}
\end{align}
where $c_{i}^{[k]}$ is the CI coefficient of the basis vector $|\Phi_i\ra$ corresponding to the $k$-th eigenstate. The parameter $\epsilon_\text{HBCI}$ is an external threshold that controls the quality of the wave function. In the limit where all determinants are selected eventually, the HBCI wave function approaches its FCI counterpart, \ie{},
\begin{align}
     E_\text{FCI} = \lim_{\epsilon \rightarrow 0} E_\text{HBCI}( \epsilon) \, ,
\end{align} 
and similarly the full complexity of the FCI configuration space is recovered.
Practically, the HBCI iterations are finally stopped if the eigenvalues stabilize, or the number of new determinants is less than a given threshold. In this work, we follow the latter and terminate the HBCI growing procedure once the number of new determinants is less than $0.1 \, \%$.

\subsection{Sequential formation of configuration basis}
\label{sec:sequ}
In order to properly gauge the convergence of nuclear properties, we employ a sequential solution of the no-core CI problem, where an additional truncation parameter is continuously relaxed.
In this application, we choose $N_\text{max}$, \ie{}, the total sum of relative HO excitation quanta with respect to the fixed (energetically lowest) base configuration $|\Phi_0 \ra$.
For fixed $\Xmax{N}$ we then further introduce a \emph{HBCI queue}
\begin{align}
    \mathcal{S}_{\Xmax{N}} = \{ \epsilon_1, ..., \epsilon_K \} \, .
\end{align}
This consists of a set of $K$ HBCI parameters ordered in decreasing size.
The HBCI procedure is then solved with an active $\Xmax{N}$-truncation for a sequence of $\epshbci$ values until $\epsilon_K$ is reached. After that, the value of $\Xmax{N}$ is incremented to $\Xmax{N}' = \Xmax{N}+2$, and the queue $\mathcal{S}_{\Xmax{N}'}$ is started.

The presence of an additional truncation parameter $\Xmax{N}$ allows for a more fine-grained growth procedure towards the FCI limit. This has the benefit of a more frequent relaxation of the CI coefficients that may immediately react to structural changes in the many-body wave function. Moreover, having configuration space organized in terms of $\Xmax{N}$ allows for robust extrapolation towards $\Xmax{N}\rightarrow \infty$ using an established exponential extrapolation laws~\cite{Maris2009ncsm}
\begin{align}
    E(\Xmax{N}) = E_\infty + a \cdot e^{-b \Xmax{N}}\, .
    \label{eq:extrapolation}
\end{align}
More recently, complementary strategies explore machine-learning (ML) driven extrapolation techniques using artificial neural networks~\cite{Knoll:2022abg,Wolfgruber:2023ehw,Knoll:2025scd,Knoll:2026rcv}.

Finally, the use of an $\Xmax{N}$-truncation manifestly ensures center-of-mass (c.o.m.) factorization, separating the many-body wave function into an intrinsic state and a c.o.m. component $|\Psi \ra = |\Phi_\text{intr.} \ra \otimes | \chi_\text{c.o.m.} \ra$~\cite{Lipkin1958com,Caprio:2020heu}.
While the $\Xmax{N}$ parameter is the most commonly used variant in no-core CI calculations, other truncations can be similarly employed, \eg{}, particle-hole-type truncations (``$\Xmax{T}$") that are more commonly encountered in shell-model calculations of active-space Hamiltonians~\cite{Caur05RMP}.

We finally highlight that the HBCI wave function (as any selected CI) procedure generally does not give an angular-momentum eigenstate, \ie{},
\begin{align}
    \la \Psi_\text{HBCI} | \mathbf{J}^2 | \Psi_\text{HBCI} \ra \neq J(J+1) \, .
\end{align}
This \emph{spin contamination} is due to the selection procedure that does not guarantee to include all determinants needed to combine into a total wave function with good angular momentum.
For the considered case of \elem{O}{16} ($J^\Pi = 0^+$), this artificial symmetry breaking is stronger for low-fidelity wave functions calculated at larger values of $\epshbci$. Reducing the HBCI threshold dynamically restores the symmetry such that, in the largest cases considered, the final angular momentum is effectively unbroken with $\la \mathbf{J}^2 \ra \lesssim 10^{-3}$.

\subsection{Implementation details}
Our implementation is strongly inspired by the previous work in quantum chemistry in Refs.~\cite{Holmes2016hbci,Sharma2017stohbci}.
We employ a proton-neutron factorization of the nuclear wave function according to~\cite{Johnson2013factorization}
\begin{align}
    | \Phi \ra = | \Phi_\pi \ra \otimes | \Phi_\nu \ra \, ,
\end{align}
where individual Slater determinants are decomposed into proton and neutron "half-determinants" 
\begin{subequations}
\begin{align}
    | \Phi_\pi \ra &= \prod_{i=1}^Z c^\dagger_i |0 \ra \, , \\
    | \Phi_\nu \ra &= \prod_{i=1}^N c^\dagger_i |0 \ra \, .
\end{align}    
\end{subequations}
The individual product is restricted to proton ($Z$) or neutron ($N$) configurations generated from the physical vacuum $|0\ra$.
The half-determinants are encoded as multi-word bitset structures that allow for a computationally efficient evaluation of excitation ranks and relative particle-hole excitation indices. Our code separately organizes proton and neutron configuration bases and builds the full many-body Hamiltonian from precomputed lists of matching half-determinants.
A detailed description of the underlying data structures and a performance analysis is provided in Refs.~\cite{Li2018semistohbci}. Due to the internal structure of the Hamiltonian construction, our current implementation is restricted to two-body operators.

A critical step in the HBCI procedure is the design of the selection of new determinants. To this end, we arrange all non-zero (normal-ordered) two-body matrix elements $ \bar h_ {pqrs}$ as a sorted list of triplets
\begin{align}
    (p,q) \quad \longrightarrow \quad \{r, s, \bar h_{pqrs} \} \, ,
\end{align}
ordered in \emph{decreasing size of $|h_{pqrs}|$}, as the absolute value of the matrix element carries the key information about the relevance of the daughter determinants.
Given a fixed parent determinant $|\Phi \ra$, we iterate over all pairs of occupied single-particle states $I = (i,j)$. For a fixed tuple $I$, we loop over all list entries $(r,s,h_{ijrs})$ and, for each allowed combination of indices, we add the determinant $|\Phi^{rs}_{ij} \ra$ to the list of next-generation determinants.
As the list was initially sorted, we can break the loop once the magnitude of matrix elements falls below the HBCI threshold $\epshbci$. 
This procedure ensures that all \ph{2} excitations are added to the parent space in each HBCI iteration.
We note that this setup requires the storage of all (non-redundant) two-body matrix elements in the $m$-scheme basis.
Even by fully exploiting permutational symmetries and Hermiticity, this rapidly involves more than 100 GB of memory if large single-particle bases are considered.

Once the configuration basis is formed, we loop over all symmetry-allowed pairs of bra and ket determinants $\la \Phi_I|$ and $| \Phi_J \ra$, and evaluate the matrix elements using Slater-Condon rules. The many-body Hamiltonian is stored in a compressed sparse-row (CSR) format, where for each row of the matrix we store a vector of the column indices and the associated value for all non-zero matrix elements. The matrix is kept in memory at all times of the algorithm. While the matrix itself is highly sparse (typically 0.001 \% non-zeros), the storage may still consume in total several hundred gigabytes in memory.
While a more economical implementation can be obtained from an on-the-fly evaluation of matrix-vector products leveraging the underlying proton-neutron factorization~\cite{Johnson2013factorization,kshell}, we choose the more straightforward variant for the sake of simplicity.

Finally, we emphasize that the iterative growth of the configuration basis allows for a \emph{warm start} of the diagonalization procedure. We take the solution of iteration $i$ as the initial guess vector $\mathbf{v}_0^{(i+1)}$ at iteration $(i+1)$. This drastically reduces the required number of matrix-vector products in the Lanczos/Davidson procedure, in particular at later iteration stages where the eigenvectors are almost stabilized. This strategy allows to converge the diagonalization procedure in well within ten iterations eventually.

\begin{figure}[t!]
    \centering
    \includegraphics[width=0.95\columnwidth]{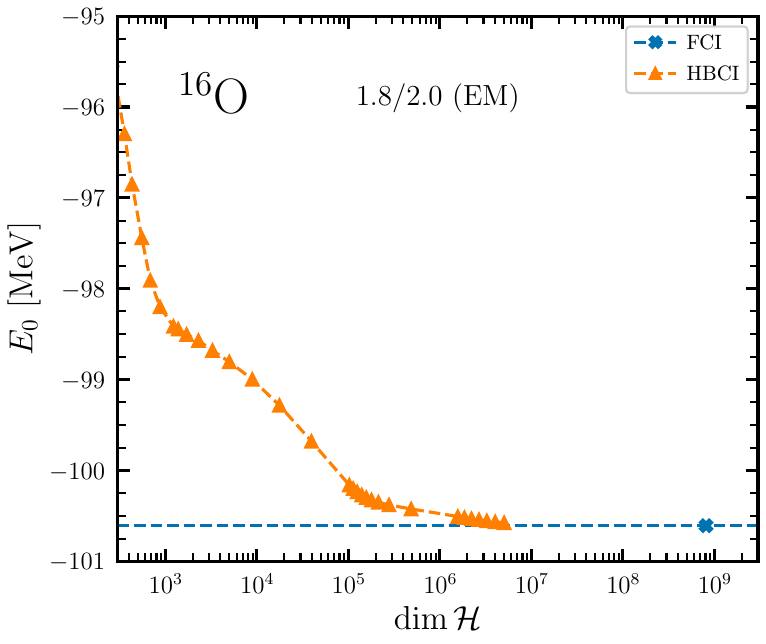}
    \caption{Comparison of HBCI results to FCI for the ground-state energy of \elem{O}{16} using the chiral \magicint{} interaction in an $\Xmax{e}=2$ model space.}
    \label{fig:fci}
\end{figure}

\section{Numerical benchmark}
\label{sec:benchmark}
\subsection{Convergence towards the FCI limit}
Before moving to realistic calculations of atomic nuclei, we perform a careful convergence analysis for a system where an FCI solution is available. To this end, we study the nucleus \elem{O}{16} in a model space consisting of three major HO shells ($\Xmax{e} = 2$) using the chiral two- plus three-body interaction from Ref.~\cite{Hebe11fits}.
The FCI dimension for this system is $\dimension = 8.1 \times 10^8$ and can be routinely performed on a modern high-performance-computing (HPC) architecture. In this work, the reference FCI values are generated using the \texttt{KSHELL} code from Ref.~\cite{kshell}.

Figure~\ref{fig:fci} demonstrates the convergence of the ground-state energy of \elem{O}{16} in the HBCI framework towards the FCI results in the same model space, $E_\text{FCI} = -100.6083 \, \MeV$. The HBCI parameters were varied between $\epshbci=10^{-1} - 10^{-4}$, leading to a configuration basis of up to about 5 million determinants.
The reference determinant has an energy of $-88.502 \, \MeV$.
Within the HBCI framework, already a very small configuration space captures the bulk of the correlation energy. Using about ten thousand determinants leads to a ground-state energy well within $1 \, \MeV$ of the FCI result.
For larger configuration spaces up to $\dimension \sim 10^6$ determinants, the ground-state energy is rapidly improved with a residual difference of less than $50 \,\keV$.
Beyond dimensions of $\dimension \sim 10^6$, the rate of convergence slows down significantly, leading to minor variational improvements of the ground-state energy.
Up to the largest considered configuration space in this example of about $\dimension \sim 5 \times 10^6$ determinants, the difference to the FCI result is less than $20 \, \keV$.
Therefore, we are able to achieve close-to FCI accuracy at a compression rate of two orders of magnitude.

\begin{figure}[t!]
    \centering
    \includegraphics[width=0.95\columnwidth]{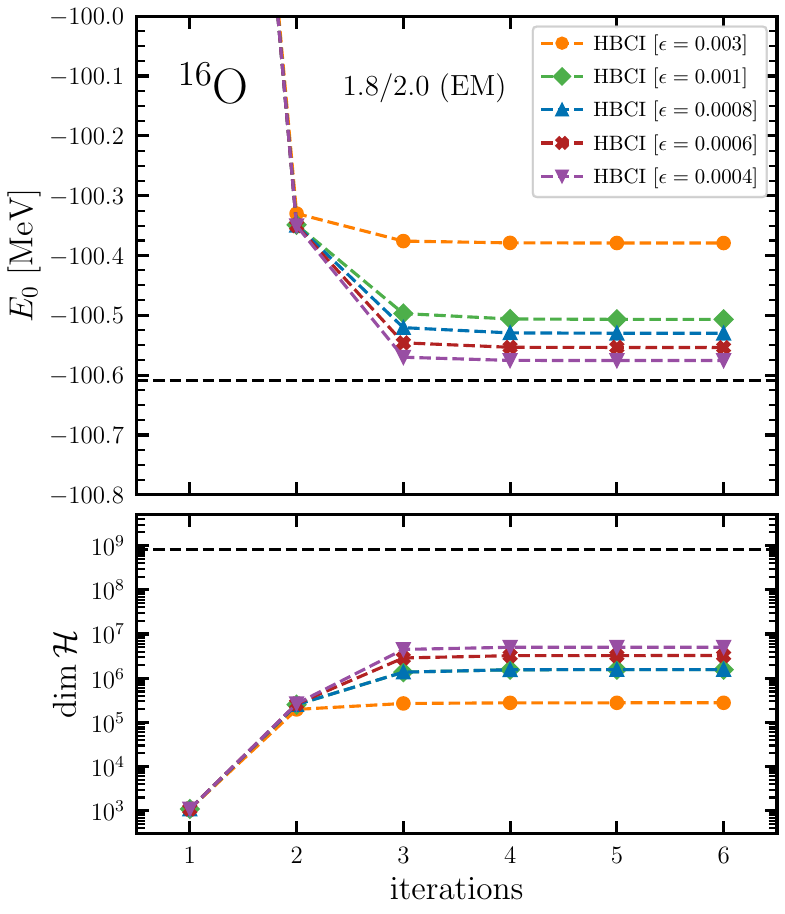}
    \caption{Ground-state energy (top) and Hilbert-space dimension (bottom) as a function of HBCI iterations for the nucleus \elem{O}{16} using the \magicint{} interaction. Different plot markers correspond to different $\epshbci{}$ values.} 
    \label{fig:iterations}
\end{figure}

\subsection{Convergence of the HBCI iterations}
We further supplement the discussion by investigating in detail the convergence of the HBCI iterations themselves. In Fig.~\ref{fig:iterations} we show the ground-state energy (top) and Hilbert-space dimension (bottom) as a function of the HBCI iteration number. In this example, we display the results of the HBCI iterations for a variety of $\epshbci{}$ values.  The HBCI procedure is in all cases converged after six iterations.
For all truncation values, the energy greatly improves in early iterations as a large number of determinants are included in the first and second iterations, building up a configuration space dominated by low-lying 2p2h excitations that drive the bulk of the correlation energy.
Then, at the third iteration, the energy starts to flatten, and much fewer configurations are added to the configuration basis. Further continuing the HBCI procedure leads only to about one extra \keV{} of binding energy at iteration six while including one more million of additional determinants.
In all cases, relaxing the $\epshbci{}$ value leads to a variational improvement of the ground-state energy, and highly accurate results can be obtained at sizable compression compared to the FCI basis. The residual discrepancy of about $20 \, \keV$ to the FCI limit can be captured from lower values of the HBCI truncation at the price of an enlarged configuration basis.

We highlight that in practice the convergence as a function of iteration number is highly system dependent. If higher-particle excitations contribute strongly to a given wave function, those determinants can only be reached in later iterations as the HBCI procedure increases the maximum excitation in the wave function by two in each iteration. As the nuclear ground-state consists of more than 99 \% of up to $\ph{4}$ excitations, fewer HBCI iterations are required.

\section{No-core calculations}
\label{sec:oxygen}

\subsection{Computational setup}
After validating the HBCI framework in a benchmark system, we now turn to realistic calculations of nuclear ground states.
Therefore, we employ the \magicint{} chiral two- plus three-nucleon interaction from Ref.~\cite{Hebe11fits}.
We represent the nuclear Hamiltonian in a spherical harmonic oscillator (HO) including 11 major shells, \ie{}, $\Xmax{e} = (2n + l)_\text{max}=10$. We further truncate nuclear three-body matrix elements at $E^{(3)}_\text{max} = e_1 + e_2 + e_3 \leq 24$, which is sufficient to converge many-body observables up to heavy systems~\cite{Miyagi2021,Tichai2024bcc}. 
We then perform a spherical Hartree-Fock calculation to optimize the underlying single-particle basis for the target nucleus.
The three-body part of the interaction is treated in the normal-ordered two-body approximation where a nucleus-specific effective two-body operator is constructed that captures three-body effects at a moderate $1-2 \%$ error~\cite{Hage07CC3N,Roth12NCSMCC3N,Ripoche2020,Frosini2021}.
Nuclear matrix elements in this work have been calculated using the \texttt{NuHamil} code by Miyagi~\cite{Miyagi2023nuhamil}.
The normal ordering of the three-body matrix elements and the initial HF calculations were performed using the \texttt{imsrg++} code by Stroberg~\cite{Stro17imsrggit}.

\begin{figure}[t!]
    \centering
    \includegraphics[width=0.95\columnwidth]{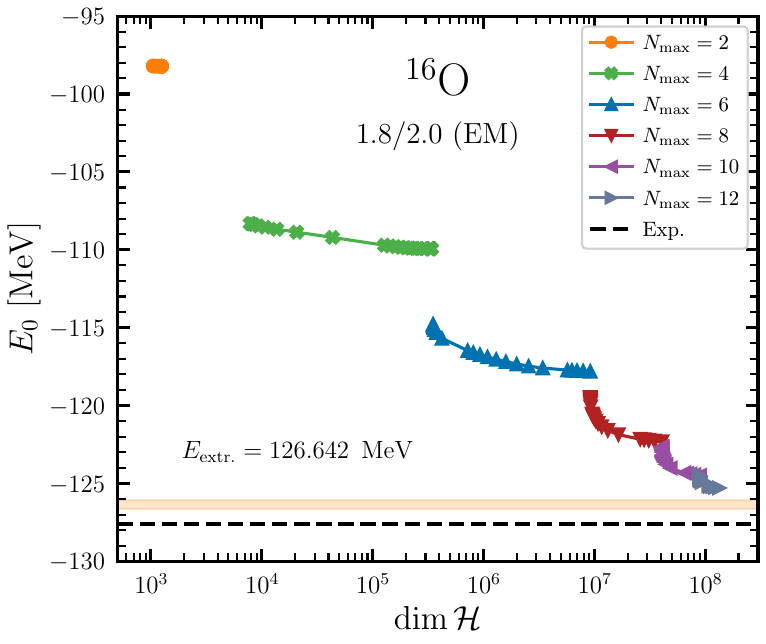}
    \caption{Ground-state energy as a function of Hilbert-space dimension for the nucleus \elem{O}{16} using the \magicint{} interaction for values of $\Xmax{N}=2,4,6,8,10$.}
    \label{fig:o16largescale}
\end{figure}

\subsection{Ground-state energy of \elem{O}{16}}
As a large-scale application, we focus on the ground-state energy of \elem{O}{16} in a large single-particle basis.
We vary the HBCI threshold between $\epshbci=10^{-1} - 6.0 \times 10^{-4}$ while allowing for arbitrary particle-hole excitations.
Due to the large number of single-particle states in this model space, an FCI calculation is out of reach.
In this work, the largest calculation included about 89 million configurations, leading to an upper bound of 
\begin{align}
 E = -125.2861 \, \MeV \, .   
\end{align}
The full HBCI run consumed about $5000$ core-h of runtime using 192 cores on an Intel Xeon Platinum 8454H.
As discussed in Sec.~\ref{sec:sequ}, the HBCI run is further split into smaller queues for a sequence of $\Xmax{N}$ values with $\Xmax{N}=2,4,6,8,10,12$. For the particular case of $\Xmax{N}=0$ the configuration basis is one-dimensional, and no HBCI truncation is applied. Its energy is given by $E_0(\Xmax{N} = 0) = -90.3089 \, \MeV$ and corresponds to the expectation value of the reference determinant $\la \Phi | H | \Phi \ra $.

In Fig.~\ref{fig:o16largescale} we display the ground-state energy as a function of Hilbert-space dimensions, where different plot markers correspond to different values of \Xmax{N}.
The dashed horizontal line marks the experimental value of $E_\text{exp.} = -127.619 \, \MeV$ according to the atomic mass evaluation AME2020~\cite{Wang2021AME2020}.
We observe that moving from one queue to the next, sudden jumps appear and the ground-state energy is very rapidly improved for relatively large values of $\epshbci{}$. As the CI wave function is allowed to explore a vastly enlarged variational space after increasing the value of $\Xmax{N}$, few additional configurations generate a lot of additional binding. This process saturates towards the end of the queue where the energetic improvement is less pronounced, but the number of additional configurations is sizeable.
Using the HBCI framework, we can target values of $\Xmax{N}$ that are out of scope for brute-force NCSM solvers.

We now apply the exponential extrapolation law from Eq.~\eqref{eq:extrapolation} to estimate the FCI result for the fixed single-particle basis. For each value of $\Xmax{N}$, we select the HBCI energies with the lowest energy (or equivalently largest dimension). Including all data points $\Xmax{N} \in \{4,6,8,10,12 \}$ into the fit, leads to a ground-state energy of $E_\infty = -126.6426 \, \MeV$. We assess the extrapolation uncertainty by removing selected data points from the fit procedure. Our final prediction is given by
\begin{align}
    E_\infty = -126.6426 \pm 0.58 \MeV \, .
\end{align}
This value deviates $1.17 \, \MeV$ (0.9 \%) from the experimental measurement. The remaining discrepancy is due to normal-ordering approximations and interaction uncertainties, and the finite single-particle basis (see Sec.~\ref{sec:comparison}).

Based on our findings, we are convinced that adding a truncation (such as $\Xmax{N}$) is highly beneficial as an organizing principle for the configuration basis. It is not only based on physical intuition, but it also allows robust extrapolation, a feature less trivial to implement (and justify) based on the $\epshbci{}$ parameter alone.

\subsection{Low-lying excited states}
\begin{figure}[t!]
    \centering
    \includegraphics[width=0.9\columnwidth]{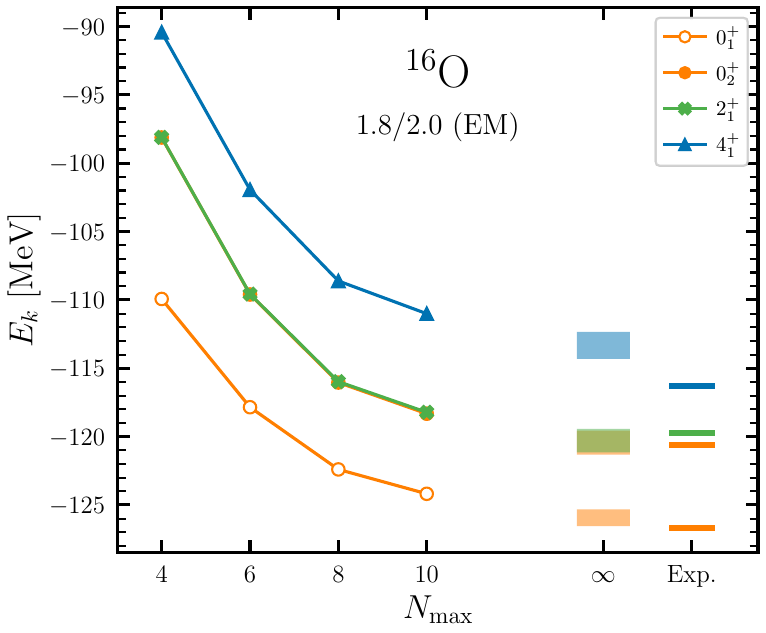}
    \caption{Low-lying natural parity states of \elem{O}{16} as a function of $\Xmax{N}$, their extrapolated values ("$\infty"$) and experimental data. Bands indicate HBCI uncertainty at fixed \Xmax{N} value (see main text for details).}
    \label{fig:o16spec}
\end{figure}

To further analyze the performance of the HBCI framework, we perform a proof-of-principle study of low-lying excited states of the natural-parity spectrum of \elem{O}{16}.
Differential quantities, such as excitation energies, commonly converge more rapidly once the truncation is relaxed. We demonstrate this by inspecting the natural parity state in Fig.~\ref{fig:o16spec} for the binding energies of the $0_2^+$, $2^+_1$, and $4_1^+$ states as a function of $\Xmax{N}$. 
The extrapolation of Eq.~\eqref{eq:extrapolation} is individually applied to the binding energies. The estimated excitation energies are given by
\begin{align}
    E^*_\text{HBCI}(0^+_2) &= 5.25 \pm 0.52\, \MeV \, , \notag \\
    E^*_\text{HBCI}(2^+_1) &= 5.40 \, \pm 0.51\MeV \, , \\
    E^*_\text{HBCI}(4^+_1) &= 12.26 \, \pm 0.60 \,\MeV \, , \notag
\end{align}
which qualitatively agree with the experimental values of $E^*_\text{exp.}(0^+_1) = 6.019 \, \MeV$, $E^*_\text{exp.}(2^+_1) = 6.917 \, \MeV$, and $E^*_\text{exp.}(4^+_1) = 10.356 \, \MeV$.
The extrapolation uncertainty is estimated by varying the minimum value of $\Xmax{N}$ included in the fitting procedure from $\Xmax{N}=4$ to $\Xmax{N}=6$.
The smaller energy difference between the $0_2^+$ and $2^+_1$ is qualitatively well captured, although at slightly too low an excitation energy. The excitation energy of the $4^+_1$ state is overpredicted by a larger margin, leading to a difference of about $1.9 \, \MeV$ compared to the experimental measurement.
Still, the HBCI spectrum is in reasonable agreement, demonstrating that the framework can be equally applied to the study of low-lying excited energies.
However, a careful analysis of center-of-mass effects and extrapolation uncertainties is required in the future to allow for robust calculations of low-lying spectroscopy.

We emphasize that the HBCI configuration basis at fixed $\Xmax{N}$ and $\epshbci$ depends on the number of eigenstates targeted in the diagonalization procedure.
The inclusion of a candidate determinant in Eq.~\eqref{eq:hbciselection} is triggered if the threshold is exceeded \emph{for any of the eigenstates}. Therefore, configurations that are irrelevant for the ground state may still be included if they couple strongly to an excited state parent. As a consequence, single-state calculations, \eg{} targeting the nuclear ground state, will always lead to the most compact wave functions and hence largest compression compared to the FCI wave function. In our example, the largest HBCI dimension is given by $123$ million configurations, significantly beyond the single-state calculation from Fig.~\ref{fig:o16largescale}.

\section{Analysis of the wave function}
\label{sec:wfanalysis}

\subsection{Particle-hole decomposition}
\begin{figure}[t!]
    \centering
    \includegraphics[width=0.9\columnwidth]{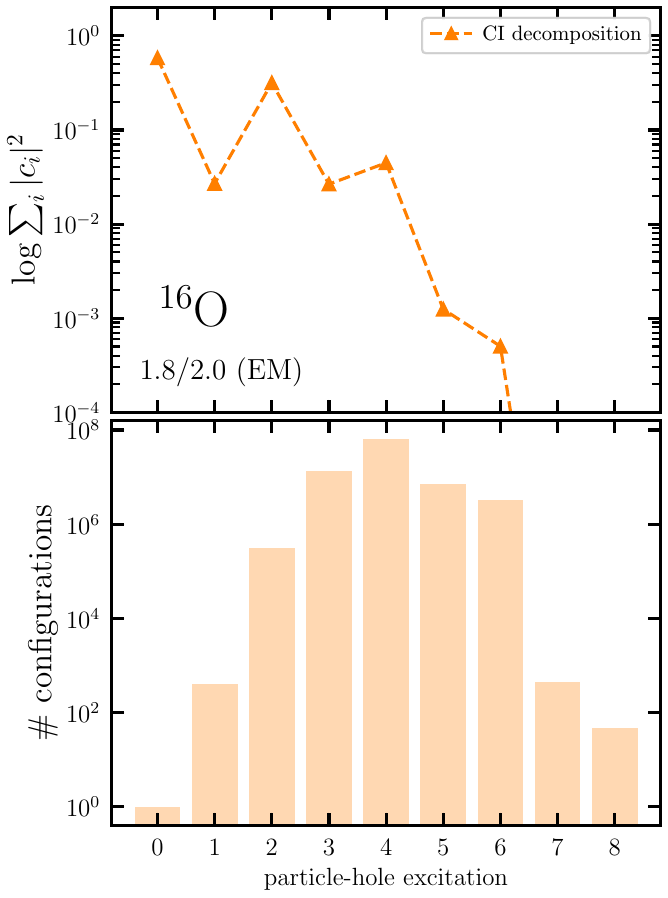}
    \caption{Weights (top) and number of configurations (bottom) of the HBCI ground state of \elem{O}{16} as a function of particle-hole excitation rank.}
    \label{fig:cidec}
\end{figure}

We continue with a detailed investigation of the HBCI ground-state wave function from Fig.~\ref{fig:o16largescale}.
As the total wave function is normalized $\sum_i |c_i|^2 = 1$, we analyze the total weight carried by all configurations of a fixed excitation rank. The decomposition is displayed in Fig.~\ref{fig:cidec}.
As expected for a closed-shell nucleus, the total wave function is dominated by its mean-field component (about 60\,\%), while the dominant correlations stem from \ph{2} correlations (31\,\%) whereas contributions of \ph{1} excitations are strongly suppressed (2.5\,\%). 
In general, higher-rank excitations fall off compared to the 2p2h excitations; 3p3h excitations contribute around 2\% while we observe an increase of 4p4h excitation to about 4\%. 
Beyond the 4p4h level both 5p5h and 6p6h excitations barely contribute with a relative weight of less than 0.1 \% in both cases, finally dropping to $10^{-7}$ for 7p7h excitations and below a threshold of $10^{-8}$ for 8p8h excitations. Higher-body excitations were not generated in HBCI procedure.

We understand the increased relevance of 4p4h excitations by comparing the CI ansatz to the coupled cluster (CC) framework~\cite{Shav09MBmethod}.
The FCI wave function can be written down from a wave operator acting on a reference state $|\Psi_\text{FCI} \ra = W | \Phi \ra$.
For the case of the CI expansion, the wave operator is given by a linear parametrization
\begin{align}
    W_\text{CI} = \sum_k C_k \, ,
\end{align}
where the operator $C_k$ promotes $k$-particle-$k$-hole excitation.
On the other hand, the wave operator in CC theory is written as an exponential operator
\begin{align}
    W_\text{CC} = \exp \Big(\sum_k T_k \Big) \ ,
\end{align}
where $T_k$ again encodes \ph{k} excitations. By matching both expansions at a fixed operator rank, we get the correspondence for the 4p4h component of the CI expansion~\cite{Shav09MBmethod}
\begin{align}
    C_4 = \frac{1}{24} T_1^4 + \frac{1}{2} T_1^2 T_2 + \frac{1}{2} T_2^2 + T_1 T_3 + T_4 \, .
\end{align}
Therefore, \ph{4} excitations in the CI expansion only enter through the explicit treatment of $C_4$ components, whereas CC theory (partly) captures such correlations through products of lower-rank excitation operators $T_1,T_2$ (and $T_3$).
As the CCSD approximation ($W_\text{CCSD} = \exp [T_1 + T_2]$) supplemented by approximate triples corrections ($T_3$) is generally sought as an accurate many-body truncation~\cite{Bind14CCheavy,Novario2020a}, it is the linearity of the CI expansion that makes it inaccurate at low truncation levels ($W_\text{CISD} = C_1+C_2$), predominantly due to the lack of terms like $C_4 \sim T_2^2$.
We conclude that any description of total binding energies from a CI framework must include explicit \ph{4} excitations in the wave function to yield competitive results with other non-perturbative approaches on bulk properties of atomic nuclei.

\subsection{$\Nho$-decomposition}
\begin{figure}[t!]
    \centering
    \includegraphics[width=0.9\columnwidth]{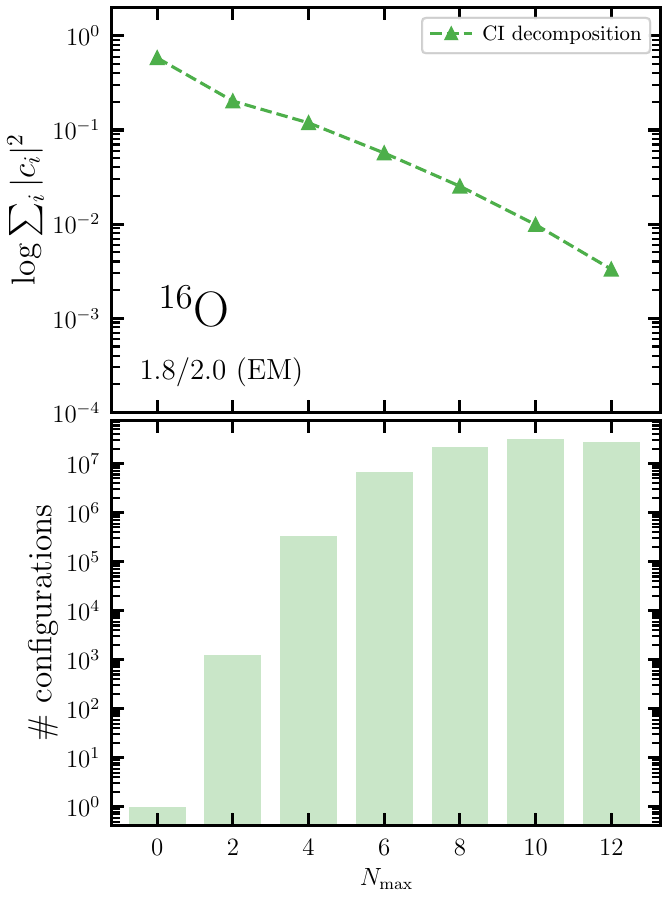}
    \caption{Weights (top) and number of configurations (bottom) of the HBCI ground state of \elem{O}{16} as a function of $\Xmax{N}$.}
    \label{fig:cidecnmax}
\end{figure}

We parallel the analysis of CI decomposition now for the case of the oscillator quanta $\Nho$ using the same many-body wave function in Fig.~\ref{fig:cidecnmax}.
For the sake of comparison, the scales on the axes are identical.
The weight of the $\Nho=0$ component is identical to the case of the 0p0h in the previous analysis, as the $\Nho=0$ space is one-dimensional, consisting only of the base determinant $| \Phi \ra$.
For higher values of $\Nho{}$, the pattern is much more regular compared to the ph-truncation: we observe a monotonous decay of the summed weight of higher values of $\Nho{}$ all the way to the largest value considered here of $\Nho{}=12$ with a total weight of about $0.2\, \%$.

Importantly, the complexity of the HBCI wave function increases more gradually with $\Xmax{N}$, where values up to $\Xmax{N}=6$ lead to very compact wave functions.
At values $\Xmax{N}=8,10$, several tens of millions of determinants are generated, leading to a much more complex CI wave function. At the same time, however, this greatly improves the variational ground-state energy (see Fig.~\ref{fig:o16largescale}).

We see that the $\Xmax{N}$-truncation in the case considered here more efficiently organizes many-body correlations compared to the ph-truncation, while at the same time, more aggressively truncating the configuration basis. This restricts the explosion in basis dimension when relaxing in a truncation scheme based on excitation rank. This is physically intuitive, as low $\Xmax{N}$ values include dominant low-energy configurations close to the Fermi surface, whereas the ph-excitation rank is agnostic about the unperturbed energy of a target configuration.
Finally, we emphasize that the dominance of certain $\Xmax{N}$-configurations can be altered in the presence of strongly correlated systems where collective effects or intruder states induce a qualitatively different distribution of $\Nho{}$ configurations~\cite{McCoy:2024kah}.

\section{Comparison to other approaches}
\label{sec:comparison}
The nucleus \elem{O}{16} has been the center of numerous studies from a variety of \ai{} many-body frameworks.
The nucleus's closed-shell character allows the use of standard single-reference methods expanded around a symmetry-conserving Hartree-Fock (HF) state in the same model space using the same interaction (in the NO2B approximation). This clearly allows for a detailed analysis of the truncation effects present in other many-body frameworks.

\begin{table}[t!]
    \centering
    \renewcommand{\arraystretch}{1.3}
    \caption{Overview of different many-body methods applied to \elem{O}{16} using the \magicint{} interaction in a model space with $\Xmax{e}=10$. All beyond-mean-field methods employ the NO2B approximation.}
    \begin{tabular*}{\columnwidth}{@{\extracolsep{\fill}}l|c}
        \hline \hline
         Method & Energy [MeV] \\
         \hline \hline
         Hartree-Fock &  \,\,-90.3089 \\
         \hline
         MBPT(2) &    -123.7155 \\
         MBPT(3) &  -126.3428 \\
         MBPT(4)~\cite{Li2026mbpt} & -127.6241 \\
         \hline 
         IMSRG(2)~\cite{Vernik2026privcomm} & -127.1668\\
         IMSRG(3f$_2$)~\cite{Cincar2026privcomm} & -127.4425\\
         \hline 
         CCSD~\cite{Aytekin2026privcomm} & -124.5443 \\
         CCSD[T]~\cite{Aytekin2026privcomm} & -127.8277 \\
         $\Lambda$-CCSD(T)~\cite{Aytekin2026privcomm} & -127.6963\\
         \hline
         HBCI [largest] & -125.2861 \\
         HBCI [extrapolated] & -126.6426\\
         \hline \hline
    \end{tabular*}    
    \label{tab:comparison}
\end{table}

In Tab.~\ref{tab:comparison} we provide an overview of widely used \ai{} techniques. The HF mean-field energy $E_\text{HF} = -90.3089 \, \MeV$, which serves as a starting point for all other approaches, is far from the fully correlated value, and about $37 \, \MeV$ (approximately $30\%$) of the total binding energy is due to many-body correlations. Already, the second-order MBPT correction captures the bulk of the correlation energy ($33.4\, \MeV$), such that the third-order correction only accounts for about $2.6 \, \MeV$ of additional binding. 
The inclusion of fourth-order corrections accounts for another $1.3 \, \MeV$ of additional binding; calculations of the fifth-order corrections in small model spaces showed very little contribution to the ground-state energy~\cite{Li:2026njw}.
This clearly hints at rapid convergence of the underlying MBPT expansion as expected from a ``soft'' chiral interaction~\cite{Tich16HFMBPT,Tichai2020review,Svensson2026}.

We extend our analysis by comparing against non-perturbative many-body calculations using the in-medium similarity renormalization group (IMSRG)~\cite{Tsuk11IMSRG}.
The single-reference IMSRG(2) value is given by $E_\text{IMSRG(2)} = -127.1668 \, \MeV$. The recently developed IMSRG(3f$_2$) approximation leads to a small negative correction of $E_{\text{IMSRG(3f}_2)}=-127.4425 \, \MeV$~\cite{He20243f2}.
For completeness, we further report the results from a valence-space IMSRG (VS-IMSRG) prediction~\cite{Bogn14SM,Stroberg2019} using a \elem{He}{4} core and a $psd$ valence space. The corresponding energy is given by $E_\text{VS-IMSRG} = -132.8475 \, \MeV$ and leads to a sizeable overestimation of the ground-state energy. While VS-IMSRG calculations generally lead to accurate results across the nuclear chart, the application to the closed-shell nucleus \elem{O}{16} is considered inaccurate due to the employed \elem{He}{4} core and the presence of cross-shell excitations between $p$- and $sd$-shell orbits~\cite{Stroberg2019}. In general single-reference IMSRG calculations lead to a discrepancy of less than $1\, \MeV$ compared to the HBCI prediction.

Non-perturbative CC calculations paint a similar picture: the most advanced coupled cluster calculation presented here, including leading triples correlations, is given by $E_\text{\ensuremath{\Lambda}-CCSD(T)} = -127.6963 \, \MeV$ in excellent agreement with the HBCI ground-state energy and the IMSRG(3f$_2$) results. The simpler CCSD ground-state energy $E_\text{CCSD}=-124.5443 \, \MeV$ is far off, and additional correlations from triple excitations captured in $\Lambda$-CCSD(T) are important in the CC expansion to quantitatively predict binding energies~\cite{Novario2020a,Vernik:2026tvi,Zurek:2026xsu}.
The simpler CCSD[T] correction, which does not properly relax the left eigenstate, yields a lower ground-state energy of $E_\text{CCSD[T]}=-127.8277 \,\MeV$, and empirically tends to overpredict the size of triple corrections compared with more refined approximation schemes. 
All CC calculations including triples correlations yield ground-state energies consistent within $1\%$ of the total binding energy.

Finally, we estimate the uncertainty due to finite-basis size effects from working in a truncated Hilbert space with $\Xmax{e}=10$. To this end, we carry out additional MBPT(2,3) and IMSRG(2) calculations in $\Xmax{e}=12,14$. These calculations generate overall about $180 \, \keV$ of additional binding across all methods. This increase is dominated by going from $\Xmax{e}=10$ to $\Xmax{e}=12$, whereas the final step to $\Xmax{e}=14$ only leads to about $5 \, \keV$ extra binding. We assume that these trends are robust and carry over to the HBCI framework, and assign a final model-space uncertainty of $200 \, \keV$ to our calculations.


\section{Summary and outlook}
\label{sec:summary}
In this work, we introduced the nuclear heat-bath configuration interaction framework as a novel approach to cope with the steep increase in computational complexity in large-scale diagonalizations of atomic nuclei.
The HBCI approach employs an adaptive construction of the configuration space based on the strength of the coupling of parent states to new candidate determinants.
This procedure allows us to systematically control the size of the CI space in terms of a threshold parameter $\epshbci$.
In our applications, we validated that the HBCI algorithm efficiently captures key correlations of the target system in a much reduced space at little loss in accuracy, and ground-state energies rapidly converge towards their FCI counterparts. Preliminary results suggest that these findings equally well apply to low-lying excited states.

We explicitly validated the performance of the HBCI approach in large-scale no-core calculations of the nuclear ground-state of \elem{O}{16}. Within the HBCI approach, the ground-state energy converges within theoretical uncertainties to the experimental value of the binding energy. We furthermore show the consistency among various state-of-the-art nuclear many-body approaches and demonstrate that HBCI is on par with non-perturbative IMSRG and CC calculations while operating at significantly compressed configuration spaces compared to the FCI limit.
Therefore, we hope that more extensive CI calculations will help to build (and constrain) future error models of many-body expansions in the future; see \eg{} Refs.~\cite{Svensson2026,Li:2026njw}.

The presented framework is agnostic about the no-core character of the configuration basis. Therefore, it can be applied straightforwardly to valence-space calculations where an inert core is frozen. For large valence spaces, the large-scale diagonalization is similarly challenging, and our HBCI approach provides a flexible yet scalable alternative to existing CI solvers, as promoted in Ref.~\cite{Wang2026hbci} in the $A\approx 80$ mass region.

Looking ahead, we envision extending our framework to large-scale spectroscopic studies of low-lying states in open-shell nuclei, including their electromagnetic transition strengths. Our newly developed CI framework will enable systematic investigations across a broad range of open-shell systems. Furthermore, nuclear response functions to electromagnetic probes can be computed within the HBCI framework using the well-established Lanczos strength-function method.~\cite{Stumpf:2017hiq,Whitehead1980}.

\textbf{Note:}
During the final phase of preparing this manuscript, Wang \emph{et al.} used the HBCI framework in the context of nuclear VS calculations and published it in Ref.~\cite{Wang2026hbci}.
The research presented in this manuscript is fully independent, and the author was unaware of other research in this direction until the final publication.

\section*{Data availability}
The data of the calculations performed in this work are publicly available on Zenodo~\cite{ZenodoHBCI}.

\begin{acknowledgments}
I thank M.~Aytekin, B.~Bally, Z.~Li, R.~Roth, A.~Schwenk, U.~Vernik and C.~Wenz for useful discussions. Moreover, I thank M.~Aytekin, M.~Cincar, Z.~Li, and U.~Vernik for sharing many-body results presented in the final comparison  of \elem{O}{16} in Tab.~\ref{tab:comparison}.
The implementation in this work was inspired by the \texttt{ARROW} code base maintained the Umrigar research group at Cornell university~\cite{arrow}.
This work was supported by the European Research Council (ERC) under the European Union's Horizon Europe research and innovation programme (Grant Agreement No.~101162059).
The author used Claude (Anthropic) to improve the wording of the manuscript and to support the generation of plotting scripts. All content was reviewed and edited by the author, who takes full responsibility for the final text and figures.
\end{acknowledgments}

\bibliography{strongint}

\end{document}